# Disorder Induced Topological Phase Transition in Time Photonic Crystals

Yukun Yang[1], Zhuo Li[1,*], Linyang Zou[2], Yujie Liu[1], Yihao Yang[3,4,5], Francisco J. Garcia-Vidal[6], Yu Luo[1,*], and Hao Hu[1,*]

*[1]National Key Laboratory of Microwave Photonics & College of Electronic and Information Engineering, Nanjing University of Aeronautics and Astronautics, Nanjing 211106, China*

*[2]Division of Physics and Applied Physics, School of Physical and Mathematical Sciences, Nanyang Technological University, Singapore 637371, Singapore*

*[3]State Key Laboratory of Extreme Photonics and Instrumentation, ZJU-Hangzhou Global Scientific and Technological Innovation Center, Zhejiang University, Hangzhou 310027, China*

*[4]International Joint Innovation Center, The Electromagnetics Academy at Zhejiang University, Zhejiang University, Haining 314400, China*

*[5]Key Lab. of Advanced Micro/Nano Electronic Devices & Smart Systems of Zhejiang, Jinhua Institute of Zhejiang University, Zhejiang University, Jinhua 321099, China*

*[6]Departamento de Física Teórica de la Materia Condensada and Condensed Matter Physics Center (IFIMAC), Universidad Autónoma de Madrid, Madrid E-28049, Spain*

[*]Corresponding authors: Hao Hu; Yu Luo; Zhuo Li

**Email:** hao.hu@nuaa.edu.cn (Hao Hu); yu.luo@nuaa.edu.cn (Yu Luo); lizhuo@nuaa.edu.cn (Zhuo Li)

**Abstract: Time photonic crystals with nontrivial topological phases can enable the emergence of temporal edge states that are localized at a desired time moment, whereas those with trivial phases cannot support these states. Interestingly, previous studies have revealed that suitable spatial disorders lead to phase transitions from trivial to nontrivial ones in chiral-symmetric spatial systems. However, whether disorders can induce such topological transitions in time-varying systems has never been explored. To fill this research gap, we systematically investigate the influence of temporal disorder on chiral-symmetric time photonic crystals with initially trivial topological phases. Our calculations reflect that sufficiently strong disorders can lead to the phase transition of time photonic crystals from trivial to nontrivial ones, i.e., a time version of the topological Anderson insulator phase. Consequently, the disorders provide a new degree of freedom to induce or smear temporal edge states, without requesting the engineering of the coupling strength in time photonic crystals. For example, a composite photonic structure with a certain disorder strength supports temporal edge states even if all the constituent time photonic crystals are initially trivial. We further show that, with judicious design, our platform applies to disorder-driven frequency-selective amplification of electromagnetic waves.**

# 1. Introduction

Time-varying media are materials whose electromagnetic parameters are structured in time.[1–8] These dynamic materials break conventional time-translation symmetry, leading to unique wave phenomena, including frequency non-conservation and intrinsic non-Hermitian characteristics.[9,10] Their distinctive properties enable novel applications in temporal dynamic wavefront shaping,[11,12] magnetic-free optical isolation,[13] and time-domain field manipulation.[14] Time photonic crystals (TPCs) represent a special class of time-varying media where the constitutive parameters (such as permittivity and conductivity in electromagnetics) undergo periodic temporal modulation.[15–23] These materials are characterized by spatially uniform but temporally periodic oscillations of electromagnetic parameters, resulting in a band structure with momentum gaps rather than frequency gaps.[16] Within these momentum gaps, TPCs support exponentially growing and decaying modes that facilitate non-resonant amplification, a remarkable property arising from their intrinsic non-Hermitian nature.[19] These exceptional characteristics enable practical applications, including non-resonant lasers,[16] enhanced resolution imaging,[15] and beam-controlled metasurfaces.[24]

To deepen the understanding of the wave physics in the TPCs mentioned above, their topological properties have become a significant research focus in recent years. Previous works have shown that TPCs with time-inversion symmetry host a topological invariant of quantized Zak phase for each dispersion band. These Zak phases directly determine the topological properties of the associated momentum bandgap. Any two topologically distinct momentum bandgaps ensure the emergence of temporal topological edge states within them.[21] In reality, temporal disorders due to, e.g., the asynchrony of active elements, are very common in the construction of TPCs. Relevant research has shown that these disorders are likely to weaken or destroy the temporal edge states even in the topological TPCs with time-inversion symmetry.[25] To overcome this issue, TPCs with chiral symmetry are timely proposed, enabling temporal topological edge states with enhanced robustness against temporal disorders.[22]

However, this robustness of revealed temporal edge states is only effective under the scenario when the disorder strength is relatively weak as compared to the interlayer refractive index contrast. Seminal works on topological Anderson insulators (TAI) have already shown that as the disorder strength continuously increases, the bandgap of traditional chiral-symmetric photonic crystals will experience band inversion, so-called topological phase transition.[26–33] This means that the disorders could be a degree of freedom to induce (annihilate) the chiral-symmetry-protected edge states if the topological phase of the photonic crystal undergoes a transition from trivial (nontrivial) to nontrivial (trivial) one. These novel edge states in TAI have found promising applications in topological filtering,[27] quantized transportation,[26] and random lasing.[30] Then, we naturally ask whether disorders could induce topological phase transitions and thereby facilitate promising disorder-driven applications in topological TPCs.

To bridge the research gap, we study the interplay between disorders and chiral-symmetric TPCs. We introduce disorders by randomly varying the refractive indices of the constitutive materials, while fixing the ratio between refractive index and temporal duration in each time slab. Our calculation of the phase diagram clearly reflects the appearance of band inversion of momentum bandgap when the disorder is sufficiently strong relative to the refractive index contrast of the TPC. This disorder-induced band inversion leads to a topological phase transition from a trivial phase to a novel temporal TAI phase. Crucially, the emergence of this temporal TAI phase enables the construction of temporal topological edge states, achieved by introducing sufficiently strong disorders into one section of a system composed of two trivial TPCs. As a direct consequence of these edge states, the transmission spectrum features a sharp dip in the center of the bandgap. Ultimately, our findings demonstrate that such a TPC-based topological system enables disorder-controlled amplification, allowing selective enhancement of transmission for both in-band and bandgap modes through flexibly tuning the disorder strength.

## 2. Results and discussion

We consider a spatially homogeneous TPC with periodic modulation of the refractive index in time [see a schematic picture in the left panel of Fig. 1(a)]. One unit cell of the TPC [highlighted with a black-dashed box in Fig. 1(a)] includes two time interfaces and three time slabs. We denote the time slab between two interfaces in the same (neighboring) unit cell as an internal (external) time slab. For convenience, the refractive index and time duration of the internal time slab are denoted as $n_1$ and $t_1$, and those of the external time slab are $n_2$ and $t_2$. Thus, the period of the TPC is $t_B = t_1 + t_2$. The TPC preserves chiral symmetry when the refractive indices and the temporal durations fulfill the condition of $t_1/n_1 = t_2/n_2 = \bar{t}$.[22] Under this condition, the TPC with chiral symmetry can be regarded as a temporal version of the SSH model [see a schematic picture in the right panel of Fig. 1(a)]. The corresponding Hamiltonian can be written as,

$$H = g_1 \sum_i \left( c_{i,B}^\dagger c_{i,A} + H.c. \right) + g_2 \sum_i \left( c_{i+1,A}^\dagger c_{i,B} + H.c. \right) \tag{1}$$

, where the Hermitian transpose term of $c_{i,B}^\dagger c_{i,A}$ ($c_{i+1,A}^\dagger c_{i,B}$) corresponds to the quasiparticle hopping from site $c_{i,B}(c_{i+1,A})$ to $c_{i,A}$ ($c_{i,B}$). The $g_1 = n_1^{-1}/(n_1^{-1} + n_2^{-1})$ [$g_2 = n_2^{-1}/(n_1^{-1} + n_2^{-1})$] is the intra-cell [inter-cell] coupling strength between the sites.

Chiral-symmetric TPCs host a topological invariant known as the winding number $\nu$. For a pristine chiral-symmetric TPC, the winding number can be formulated in frequency Brillouin zone as,[22]

$$\nu = \frac{1}{2\pi} \int\limits_0^{2\pi} \partial_{(\omega_B t_B)} \arctan \frac{P_y}{P_x} \mathrm{d}(\omega_B t_B) \tag{7}$$

, where $P_x = \langle \psi | \sigma_x | \psi \rangle$, $P_y = \langle \psi | \sigma_y | \psi \rangle$, $\sigma_x$ and $\sigma_y$ are the first and second Pauli matrices, and $|\psi\rangle$ refers to the eigenfunction of the frequency-space Hamiltonian matrix $H(\omega)$. By leveraging this mechanism, we obtain two distinct values of winding numbers by constructing two types of unit cells. Such a unit cell type is distinguished by the magnitude between the unity and the refractive index contrast $m$ (defined as $m = n_2/n_1$) of the TPCs. Specifically, when $m < 1$ (that is $g_1 < g_2$), the $\nu = 1$, showing a nontrivial topological phase. On the other hand, when $m > 1$, (that is $g_1 > g_2$), the $\nu = 0$, indicating a trivial topological phase. Accordingly, by configuring the parameters of $\bar{t} = 1$ fs, $n_1 = 2$ and $n_2 = 2.05$ with $m = m_0 = 1.025$, we design a pristine chiral-symmetric TPC that exhibits a trivial topological phase [see Fig. 1(b)]. The dispersion relation of this TPC is plotted in Fig. 1(c). The momentum bandgaps emerge at $k \cdot (2c\bar{t}/\pi) = (2x + 1)$ with $x$ being an integer [see blue regime in Fig. 1(c)].

Such a trivial TPC with chiral symmetry can undergo a topological transition when subjected to sufficiently strong temporal disorders. To demonstrate this, we first construct a disordered TPC by perturbing the refractive indices of each time slab. For the disorder configuration, we set the disordered refractive indices of the internal (external) time slabs $n_1^d$ ($n_2^d$) as $n_1^d = n_1 + W_1\Omega$ ($n_2^d = n_2 + W_2\Omega'$), where $\Omega$ and $\Omega'$ are independent random numbers generated uniformly from [-0.5,0.5]. Here, $W_1 = w/2$ and $W_2 = w$ are quantities associated with the disorder strength $w$. To ensure that the chiral symmetry holds in each group of disorder configurations, we fix the time duration of the internal and external slabs ($t_1^d$ and $t_2^d$) with $n_1^d/t_1^d = n_2^d/t_2^d = \bar{t}$. Under such a disorder configuration, the coupling strength of the disordered TPC model changes to,

$$g_1 = \frac{n_2 + W_2\Omega'}{n_1 + W_1\Omega + n_2 + W_2\Omega'}, \qquad g_2 = \frac{n_1 + W_1\Omega}{n_1 + W_1\Omega + n_2 + W_2\Omega'}. \tag{3}$$

Then, we investigate the relationship between the disorder strength and the topological phase of the TPC, by calculating the localization length $\Lambda$ of the disordered TPC model. Inspired by the conventional theory for disordered chiral-symmetric systems,[34] the localization length of our model can be defined as [see derivation details in Section S2 of the supplemental information],

$$\Lambda^{-1} = \left| \ln \left[ \frac{|2n_1 + W_1|^{\left(\frac{n_1}{W_1}+\frac{1}{2}\right)} |2n_2 - W_2|^{\left(\frac{n_2}{W_2}-\frac{1}{2}\right)}}{|2n_1 - W_1|^{\left(\frac{n_1}{W_1}-\frac{1}{2}\right)} |2n_2 + W_2|^{\left(\frac{n_2}{W_2}+\frac{1}{2}\right)}} \right] \right| \tag{4}$$

As illustrated in Fig. 1(f), for our TPC model with $m = m_0$, the corresponding $\Lambda$ (see purple-dashed line) diverges at a critical disorder strength of $w_0 = 1.758$ (see green-dashed line), implying a topological phase transition appearing at $w_0$. To further confirm this phase transition, we calculate the winding number of the disordered chiral-symmetric TPC. For the disordered TPC system, the corresponding winding number can be evaluated by,

$$\nu = \frac{1}{N} \mathrm{Tr}\{Q_{-+}[X, Q_{+-}]\} \tag{5}$$

, where $X$ is the position operator. $Q_{+-} = S_+ Q S_-$ and $Q_{-+} = S_- Q S_+$, are the components of $Q = P_+ - P_-$, where $P_+ = \sum_{n,(p_n>0)} |\psi_n\rangle\langle\psi_n|$ ($P_- = \sum_{n,(p_n<0)} |\psi_n\rangle\langle\psi_n|$) is the projector onto the positive (negative) momentum spectrum in Fig. S1 [see more detail in Section S1 of supplemental information]. Here, $S_+ = \mathrm{diag}[1,0,1,0,\ldots 1,0]$ and $S_- = \mathrm{diag}[0,1,0,1,\ldots 0,1]$ are the corresponding spectral projectors. Using Eq. (5), we compute $\nu$ as a function of $w$ for $m = m_0$. As shown in Fig. 1(g), $\nu$ maintains 0 for $w$ below the threshold $w_0$, but changes to 1 when $w$ exceeds $w_0$. Such a topological transition enables us to construct disordered TPCs with distinct topological phases by controlling the disorder strength. To illustrate this, we construct two disordered TPC models by introducing disorders with $w = w_a$ [see Fig. 1(d)] and $w = w_b$ [see Fig. 1(e)] into a trivial chiral-symmetric TPC. As shown in Fig. 1(g&h), the one with disorder strength $w_a$ exhibits a trivial topological phase (highlighted in red), while the one with $w_b$ exhibits a temporal TAI phase (highlighted in blue).

Disorder-induced temporal TAI phase can enable the emergence of temporal topological edge state at the interface of a topologically trivial time photonic crystal. To demonstrate this, we construct a system composed of a TPC with chiral symmetry [see Fig. 2(a)]. To ensure the topological phase of such a TPC is initially trivial, we configure the parameters of TPC as $n_1 = 2$, $m = m_0$ and $N = 60$. According to their temporal sequence, we divide the TPCs into two parts. We keep the temporal preceding one pristine while introducing disorders with strength $w$ into the temporal succeeding one. By increasing the $w$ from 0 to 2, the transmission coefficient of the system keeps decreasing at the center of the bandgap $k = k_0$ [see Fig. 2(c)]. Eventually, the disordered TPC will undergo a topological transition from the trivial to the temporal TAI phase when $w$ exceeds the critical threshold $w_0$. As a result, when $w < w_0$, the two parts of the TPC exhibit the same trivial phase [see red area of the Fig. 2(b)] and the temporal edge state would not occur. As demonstrated by a typical result at $w = 0$, the transmission spectrum of the system exhibits field enhancement within the bandgap [see the red curve in Fig. 2(d&e)]. When $w > w_0$, driven by disorders, the disordered TPC undergoes a transition to the temporal TAI phase [see the blue area of Fig. 2(b)]. As demonstrated by a typical result at $w = 1.9$, this disorder-induced topological transition leads to the emergence of topological edge states, as manifested as a sharp dip within the bandgap of the transmission spectrum [see the blue curve in Fig. 2(d)] and a localized field at the time domain wall [see Fig. 2(f)].

We further show that the topological phase transition occurs at a fixed refractive index contrast over the unity in a TPC in the presence of strong disorders. To demonstrate this, we also construct a system composed of two TPCs with chiral symmetry. For convenience, we denote the temporally preceding (succeeding) TPC as TPC1 (TPC2) with $m$ being $m_1(m_2)$ and $w$ being $w_1(w_2)$. We ensure both the values of $m_1$ and $m_2$ are above unity, i.e., $m_1 = 1.2$ and $m_2$ is varied from 1.01 to 1. Under strong disorders condition (i.e., $w_1 = w_2 = 2$), the temporal topological edge state emerges at the interface between the two TPCs when $m_2$ is relatively small [see blue regime in Fig. 3(f)]. As evidenced by a typical example of $m_2 = 1.01$, a sharp dip appears within the bandgap of the TPC [see blue curve in Fig. 3(h)], accompanied by a localized field at the time domain wall [see Fig. 3(i)]. Remarkably, as $m_2$ increases, the transmission spectrum of the bandgap center (i.e., $k = k_0$) exhibits a continuous increase [see Fig. 3(g)]. Eventually, such a disorder-induced topological edge state is disappearing [see pink regime in Fig. 3(f)], as the increase of $m_2$ drives TPC2 from a temporal TAI phase to a trivial topological phase. As evidenced by a typical example of $m_2 = 1.07$, the transmission within the bandgap exhibits significant field enhancement [see Fig. 3(h&j)]. For controlled comparison, we analyze the system under weakly disorder conditions (i.e., $w_1 = w_2 = 0.2$), while keeping the setups of $m_1$ and $m_2$ identical to the above setting.

As illustrated in Fig. 3(a&b), the variation of $m_2$ (within the range of $m_2 > 1$) would not lead to the emergence of the temporal topological edge state. As evidenced by typical examples of $m_2 = 1.07$ and $m_2 = 1.01$, the transmission is always amplified within the bandgap [see Fig. 3(c)], with the corresponding field continuously enhanced [see Fig. 3(d&e)].

Finally, the proposed disordered system allows for disorder-controlled amplification. To demonstrate this, we compare the magnitude-frequency response of the pristine (with $w = 0$) and the disordered (with $w = 1.9$) TPC-based system [with the identical setup in Fig. 2(a)] to an input signal, respectively. To highlight the selective amplification effect, we employ a modulated Gaussian pulse packet [see Fig. 4(c&d)] with two central frequency components, i.e., $f_1$ (within the dispersion band of the TPC) and $f_2$ (within the bandgap of the TPC), as the input signal to both systems. As shown in the field distribution in Fig. 4(a&b), the two transmitted signals from output a (pristine system) and output b (disordered system) are both amplified. To quantitatively compare their amplification properties, we extract the temporal distribution of pulses at output a [see Fig. 4(e)] and output b [see Fig. 4(g)]. For the pristine system, the amplitude of the signal at $f_2$ is more than twice that of the incident signal, while the amplitude of the signal at $f_1$ remains unchanged [see Fig. 4(f)]. This amplification occurs because the momentum bandgap in pristine TPC offers the gain to the signal at $f_2$, while the dispersion band purely provides a conventional transmission channel to the signal at $f_1$. In contrast, the amplitude of the signal at $f_2$ remains nearly unchanged, whereas the amplitude of the signal at $f_1$ is amplified to almost twice that of the incident signal in the disordered system. The disappearance of amplification of signal at the bandgap center ($f_2$) is due to the emergence of temporal edge states, which induce a suppression of the gain within the bandgap. On the other hand, the band-edge modes (e.g., the signal at $f_1$) tend to experience energy growth in disordered TPCs, which has also been revealed by several recent works.[23,35]

## 4. Conclusion

In conclusion, we construct a chiral-symmetric TPC system. By introducing sufficiently strong temporal disorder into this system, the TPC undergoes a topological transition from a trivial phase to a distinct temporal TAI phase, which enables initially trivial TPCs to support temporal topological edge states. Beyond supporting topological edge states, our proposed TPC system is also capable of disorder-controlled amplification of waves at different frequencies. This ability of frequency-selective amplification provides a promising basis for signals encoded in time-varying media. Building on these results, our work offers a valuable paradigm for exploring disorder-driven topological transitions in higher-dimensional time-varying media, enriching the classifications of topological Anderson insulator states. Beyond photonics, our work also paves the way for future studies of disorder-induced time-varying topological states across a variety of physical platforms, including mechanical,[36] acoustic,[27] and cold-atom systems.[28]

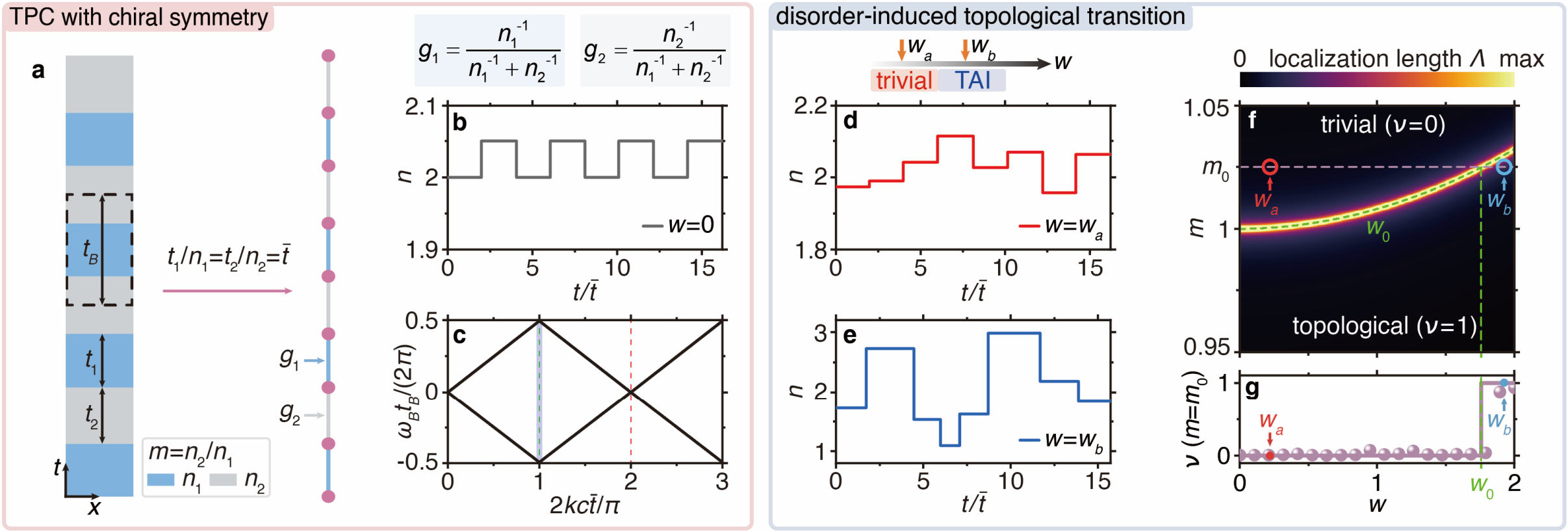

**Figure 1.** Fundamental properties of the TPC with chiral symmetry and disorder-induced topological transition. (a-c) Schematic of the TPC with chiral symmetry in the disorder-free case. (a) Continuous model of pristine TPC (left). A unit cell (see black-dashed box) with parameters (refractive index $n_1$, time duration $t_1$) for the internal slab and ($n_2$, $t_2$) for the external slab, giving period of TPC $t_B = t_1 + t_2$. The intrinsic refractive index contrast is denoted as $m = n_2/n_1$. In our analysis, we set $m = m_0$ as the initial value. Under the condition of $t_1/n_1 = t_2/n_2 = \bar{t}$, this continuous model is equivalent to a discretized model preserving chiral symmetry (right) with intra-coupling strength $g_{\text{intra}}$ and inter-coupling strength $g_{\text{inter}}$. (b) The temporal variation of refractive index in the pristine TPC. (c) The dispersion relation between $\omega$ and $k$ for the TPC as obtained from the continuous model. (d-g) Disorder-induced topological transition in TPCs with chiral symmetry. (d, e) The temporal variation of refractive index in disordered TPCs with different disorder strengths $w$. In (d), $w = w_1$, and in (e) $w = w_2$. (f) The calculated localization length $\Lambda$ as a function of $m$ and $w$. The relationship between $\Lambda$ and $w$ at $m = m_0$ is highlighted with a purple-dashed line. At this specific $m_0$, when $w < w_0$ ($w > w_0$) the corresponding winding number $\nu$ is 0 (1), signifying an occurrence of topological transition at $w = w_0$ (see green-dashed line). The disordered TPCs in (d) [(e)] thus exhibit trivial (topological) phases, with their corresponding $\Lambda$ marked in red (blue). (g) The calculated $\nu$ as a function of $w$ at $m = m_0$.

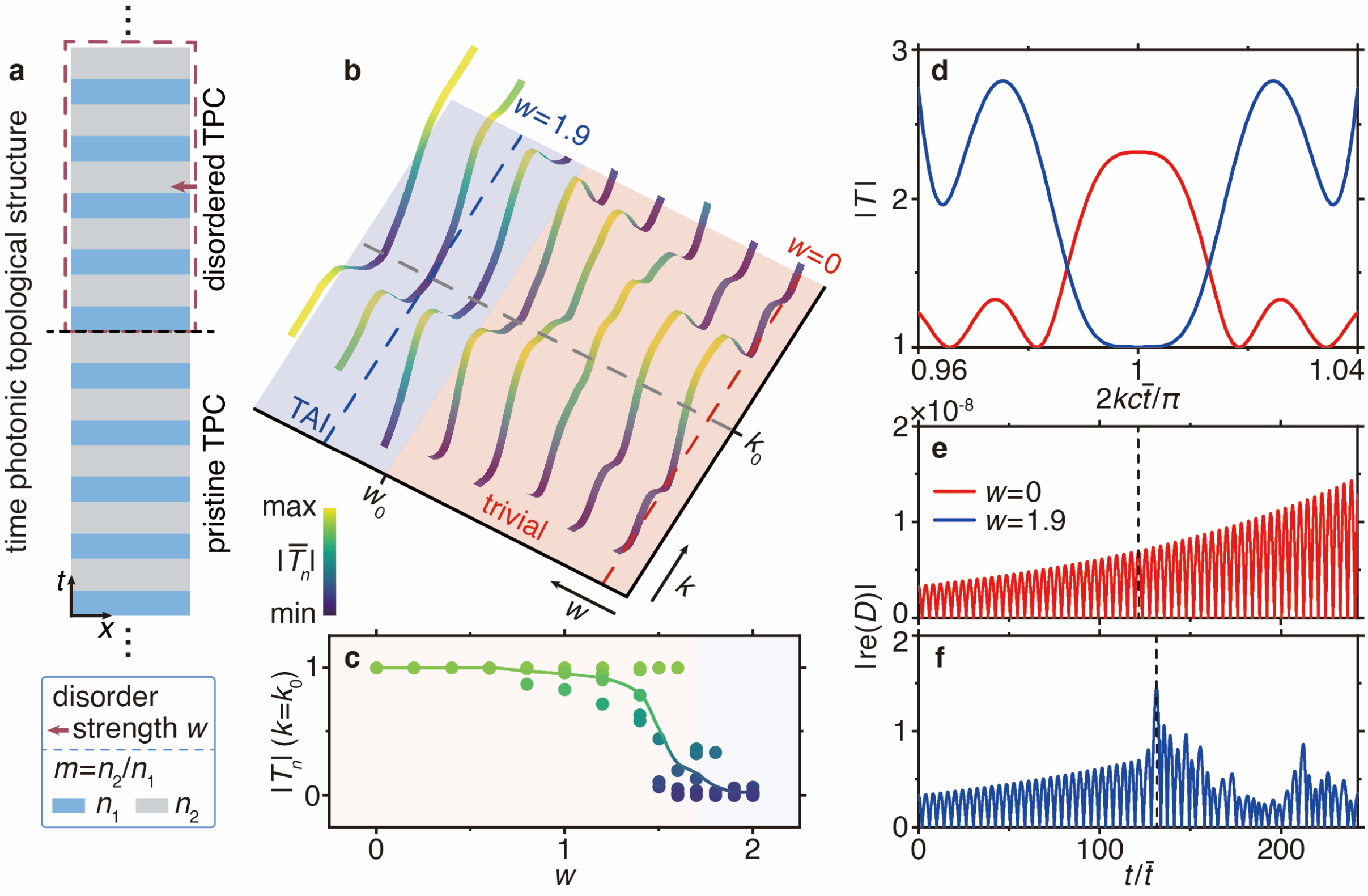

**Figure 2.** Temporal topological Anderson insulator based on TPC structure with disorders. (a) Time photonic structure constructed by two TPCs with chiral symmetry. The intrinsic refractive index contrast of each TPC is selected as $m_0$. We introduce disorders with strength $w$ into the TPC at the top of the panel (highlighted with a purple-dashed box), while maintaining the bottom TPC in a disorder-free state. (b, c) The transmission spectrum as a function of momentum and $w$. In (b), the normalized transmission coefficient $|\overline{T_n}|$ under each $w$ is obtained by averaging over 100 independent disorders. As the increase of $w$, the topological phase of disordered TPC undergoes a transition from a trivial (red regime) to a TAI phase (blue regime). Panel (c) shows the relationship between the normalized transmission coefficient $|T_n|$ and $w$ at $k = k_0$ (5 typical $|T_n|$ for each $w$). (d) Comparison of transmission spectra of the time photonic structure, for $w = 0$ (red curve) and $w = 1.9$ (blue curve). (e, f) Comparison of electric displacement distributions, for $w = 0$ (red curve) and $w = 1.9$ (blue curve). The corresponding incident momentum is set as $2kc\bar{t}/\pi = 1$.

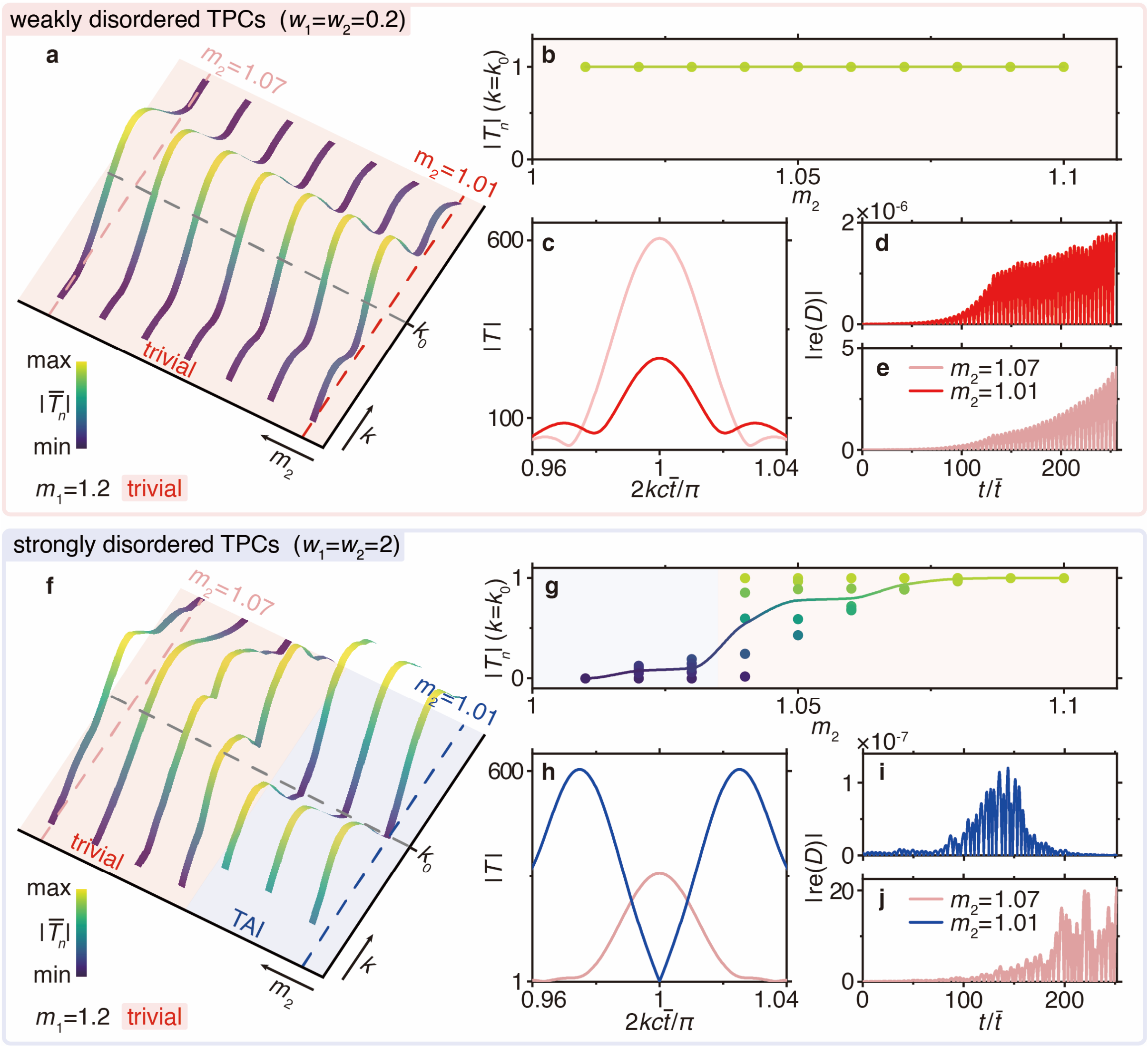

**Figure 3.** Dependence of transmission behavior on the intrinsic refractive index contrast of the TPC in the weakly and strongly disordered cases. The time photonic structure is constructed by two TPCs with chiral symmetry. We denote the temporally preceding (succeeding) TPC as TPC1 (TPC2). The intrinsic refractive index contrast of TPC1 (TPC2) is $m_1$ ($m_2$). Here, we fix $m_1 = 1.2$ and vary $m_2$ from 1.01 to 1.1. TPC1 and TPC2 are introduced with disorders with strength $w_1$ and $w_2$, respectively. In (a-e), the TPCs are introduced with weaker disorders $w_1 = w_2 = 0.2$, while in (f-j), the TPCs are introduced with stronger disorders $w_1 = w_2 = 2$. (a, f) Transmission spectra as a function of $m_2$ and momentum. The $|\overline{T_n}|$ under each $m_2$ is obtained by averaging over 100 independent disorders. (b, g) Relationships between $|T_n|$ and $m_2$ at $k = k_0$ (5 typical $|T_n|$ for each $m_2$). (c, h) Comparison of the transmission spectra of the time photonic structure for $m_2 = 1.07$ (pink) and $m_2 = 1.01$ [red in (c) and blue in (h)]. (d, e) Electric displacement distributions at $2kc\bar{t}/\pi = 1$ in (c), for $m_2 = 1.01$ (red) and $m_2 = 1.07$ (pink). (i, j) Electric displacement distributions at $2kc\bar{t}/\pi = 1$ in (h), for $m_2 = 1.01$ (blue) and $m_2 = 1.07$ (pink).

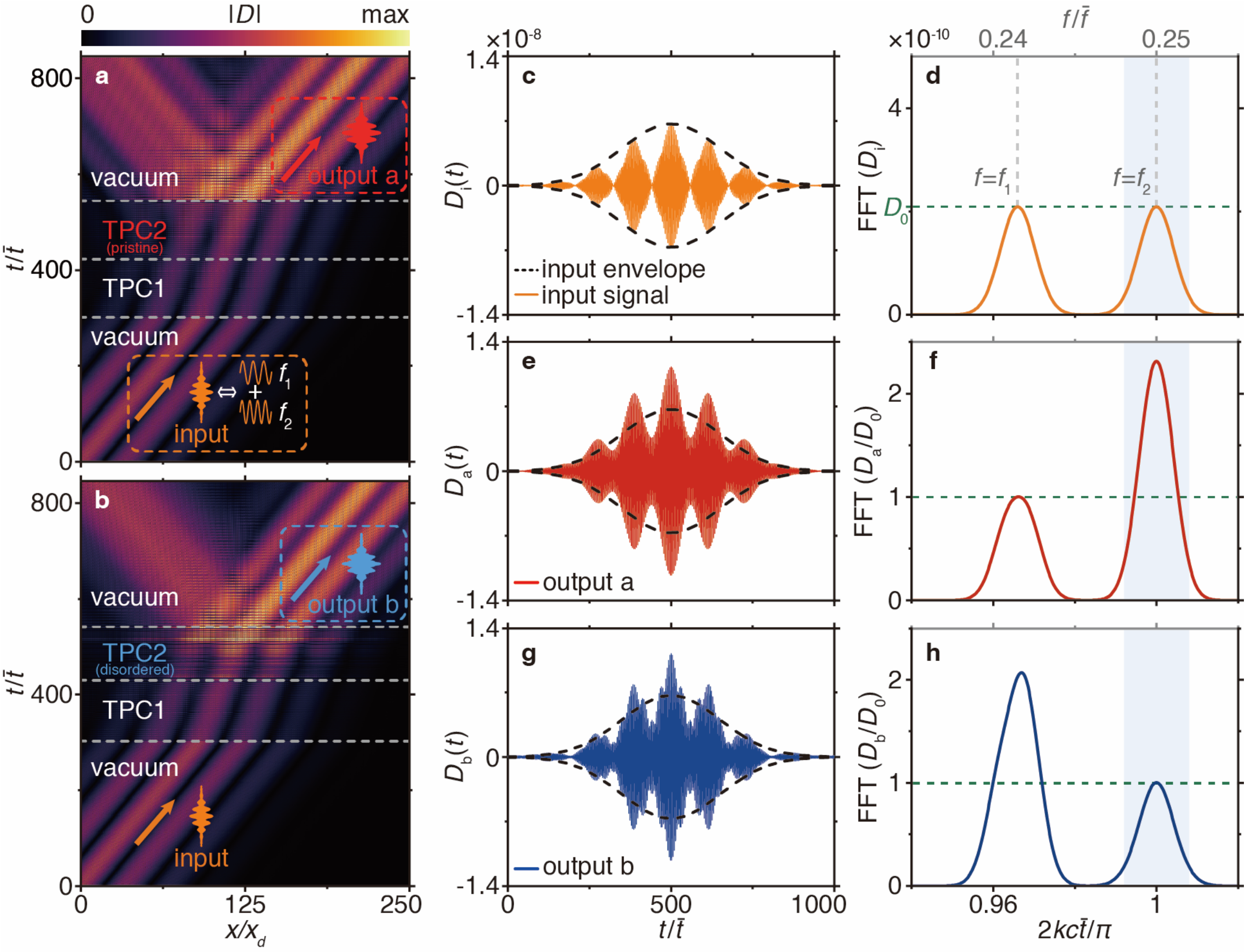

**Figure 4.** Frequency-selective field amplification based on time photonic system with disorders. (a, b) Electric displacement distribution of time photonic system [with the same setup in Figure 2 (a)] excited by an incident pulse (highlighted in orange), where in (a) $w = 0$ and in (b) $w = 1.9$. The transmitted waves in (a) and (b) are denoted as output a (highlighted in red) and output b (highlighted in blue), respectively. (c) Waveform of input wave. (d) Fast Fourier transform (FFT) result of input wave. (e) Waveform of output a. (f) FFT result of output a. (g) Waveform of output b. (h) FFT result of output b. In (d, f, h), the bandgap region of the TPC is highlighted in blue in panels.